\documentclass[a4paper, amsfonts, amssymb, amsmath, reprint, showkeys, nofootinbib, twoside]{revtex4-1}
\usepackage{siunitx}
\usepackage[english]{babel}
\usepackage[utf8]{inputenc}
\usepackage[colorinlistoftodos, color=green!40, prependcaption]{todonotes}
\usepackage{amsthm}
\usepackage{mathtools}
\usepackage{physics}
\usepackage{xcolor}
\usepackage{graphicx}
\usepackage[left=23mm,right=13mm,top=35mm,columnsep=15pt]{geometry} 
\usepackage{adjustbox}
\usepackage{placeins}
\usepackage[T1]{fontenc}
\usepackage{lipsum}
\usepackage{csquotes}
\usepackage[pdftex, pdftitle={Article}, pdfauthor={Author}]{hyperref} 
\begin{document}
\title{Photon transport and spatial requirements for optogenetic control of cardiac scroll waves}

\author{Navneet Roshan}
\thanks{These authors contributed equally to this work.}
\affiliation{Nantes Université, INSERM, l'institut du thorax,
F-44000 Nantes, France}

\author{Laura Diaz-Maue}
\thanks{These authors contributed equally to this work.}
\affiliation{Max Planck Institute for Dynamics and 
Self-Organization, G\"{o}ttingen, Germany}
\affiliation{DZHK e.\,V. (German Center for Cardiovascular 
Research), Partner Site Lower Saxony, G\"{o}ttingen, Germany}

\author{Claudia Richter}
\email{CRichter@dpz.eu}
\affiliation{DZHK e.\,V. (German Center for Cardiovascular 
Research), Partner Site Lower Saxony, G\"{o}ttingen, Germany}
\affiliation{Translational Cardiac Optics Research, 
Laboratory Animal Science Unit, German Primate Center -- 
Leibniz Institute for Primate Research, G\"{o}ttingen, Germany}

\author{Rupamanjari Majumder}
\email{rupamanjari.majumder@univ-nantes.fr}
\affiliation{Nantes Université, INSERM, l'institut du thorax,
F-44000 Nantes, France}
\date{\today}

\begin{abstract}
The optical control of self-sustained excitation waves in 
three-dimensional excitable media depends on how spatially 
patterned illumination is redistributed by absorption and 
scattering. In optogenetically sensitized cardiac tissue, 
this interplay offers a route to low-energy defibrillation 
through the termination of spiral and scroll waves. However, 
the physical relationship between emitter arrangement, 
intramural light transport, and re-entry termination remains 
poorly understood. Here, we develop a mathematical framework 
that couples micro-light-emitting diode ($\mu$LED) emission, 
three-dimensional photon diffusion, and nonlinear cardiac 
excitation dynamics through channelrhodopsin-2 kinetics. 
The framework links spatially patterned epicardial 
illumination to volumetric light distributions and the 
resulting electrical response within an idealized mouse 
ventricle. Experimental measurements of light transmission 
through mouse ventricular tissue support the predicted 
dependence on wall thickness and illumination configuration. 
While absorption limits optical penetration, scattering 
promotes lateral spreading and overlap between the optical 
fields of neighboring emitters, thereby modifying the 
spatial extent of myocardial recruitment. At a fixed 
stimulus amplitude, fully activated arrays intermittently 
initiate propagating excitation waves, whereas sparse 
arrays fail to produce consistent propagation. The 
termination of re-entry imposes additional spatial 
constraints on optically induced excitation. In a simulated 
state sustained by two counter-rotating scroll waves, a 
single fully activated plate eliminates the ipsilateral 
wave but leaves the contralateral wave intact. With four 
sparsely activated plates, both waves persist around regions 
of optically induced depolarization. Only four fully 
activated plates displace both scroll waves toward the basal 
boundary, where they terminate. The developed framework 
identifies intramural photon transport as the physical link 
between emitter arrangement and excitation-wave dynamics, 
revealing distinct spatial requirements for excitation 
initiation and re-entry termination. These findings provide 
a physics-based foundation for the design of patterned 
illumination systems for optogenetic defibrillation.
\end{abstract}

\keywords{spiral waves, optogenetics, light transport, excitation threshold,  defibrillation, cardiac electrophysiology}

\maketitle

\section*{Introduction}
\label{introduction}
Optogenetics has emerged as a powerful approach for controlling  
 electrical activity using light.  
By genetically introducing light-sensitive ion channels into excitable cells, optogenetics enables control of cellular activity through illumination specific to wavelength, millisecond temporal resolution and high spatial precision~\citep{Boyden2005,Deisseroth2011,Arrenberg2010,boyle2018cardiac}. Whereas conventional electrical defibrillation relies on strong electric fields that recruit large regions of myocardium and can cause pain, skeletal-muscle activation, and tissue damage~\citep{Zoll1956,WALCOTT200359,Jayam2005,Nikolski2005}, optogenetic stimulation enables spatially targeted control of cardiac excitation, offering a potential route through non-electric, low-energy, and hence painless defibrillation.

Over the past two decades, substantial experimental and theoretical effort has 
been devoted to investigate whether optogenetic stimulation can effectively control the nonlinear excitation patterns underlying complex cardiac electrical activity~\citep{Entcheva2021}. Among these excitation patterns, spiral and scroll waves are of particular interest because they arise spontaneously and form self-sustained rotors in nonlinear excitable media~\citep{RevModPhys.65.851}. In fact, their dynamics span stable rotation, drift, breakup, and spatiotemporal chaos, which have been studied extensively using concepts from nonlinear dynamics, mathematical modeling, electrophysiology, and control theory \citep{Winfree1994,Davidenko1992,Pertsov1993,Efimov1999}. The combination of optogenetics with this setting adds another conceptual layer to the problem: optical transport determines where and how much perturbation is delivered, ion-channel kinetics determine how absorbed light modifies cellular electrophysiology, and the resulting perturbation interacts with excitation waves whose dynamics are intrinsically nonlinear.

Much of the biomedical motivation for cardiac optogenetics has focused on reducing the optical energy required for successful control, thus reducing potential phototoxic effects or tissue heating \citep{kanaporis2012optical, zgierski2020cardiac}. Significant research has also been conducted to develop opto-tools that work at different wavelengths~\citep{Piatkevich_Boyden_2024}. Large-area illumination can recruit substantial regions of myocardium and has been shown experimentally to terminate ventricular arrhythmias~\citep{Bruegmann2016,bruegmann2018energy,Crocini2016,Nyns2017,QuinonezUribe2018}. Computational studies similarly indicate that the efficacy of optical stimulation depends strongly on the amount of tissue reached by light~\citep{Bruegmann2016,Karathanos2016}.
These observations naturally motivate strategies for delivering light over large portions of the myocardium, using conformal devices containing distributed arrays of microscale light-emitting diodes ($\mu$LEDs)~\citep{Xu2014,Ausra2022,Madrid2021}.

For the physics of excitable media, however, optogenetics offers a possibility that extends beyond simply replacing a strong electrical stimulus with an optical one. Because illumination can be patterned in both space and time, light can be used to perturb selected parts of tissue to control excitation pattern such as spiral or scroll waves. Spatially structured illumination has consequently been used to create or eliminate phase singularities associated with such waves, induce drift, reshape the drift trajectories, and otherwise manipulate spiral-wave evolution~\citep{majumder2018optogenetics,Majumder2022,DiazMaue2024}. In this regime, optogenetics becomes not only a means of terminating electrical activity, but a tool for controlling pattern formation in a nonlinear excitable medium. 

An important distinction in cardiac optogenetics is between subthreshold and suprathreshold stimulation. Suprathreshold illumination directly triggers action potentials, whereas subthreshold illumination modulates tissue excitability without independently initiating excitation. Both regimes can influence spiral-wave dynamics through distinct mechanisms, with high-subthreshold (near-threshold) patterned illumination offering a means to control wave propagation without directly triggering new excitation~\citep{majumder2018optogenetics,hussaini2021drift,Majumder2022,majumder2021pulsed}.

Much of our understanding of patterned optical arrhythmia control comes from two-dimensional (2D) models, where the imposed illumination pattern closely corresponds to the spatial distribution of optogenetic activation. In three-dimensional (3D) tissue, however, light transport complicates this relationship. At tissue interfaces, light undergoes partial reflection and transmission, while absorption and scattering within the myocardium attenuate and redistribute irradiance~\citep{Haskell1994}. This is particularly relevant for blue light used in optogenetics based on channelrhodopsin-2 (ChR2). Blue light has limited tissue penetration~\citep{Zaglia2015}. Scattering also causes light from neighboring $\mu$LEDs to overlap, producing a 3D irradiance distribution that depends on source arrangement, tissue geometry, and optical properties of the illuminated material. Thus, the resulting electrophysiological response cannot be inferred directly from the applied surface illumination pattern.

Here, we develop a computational framework coupling light transport from spatially distributed $\mu$LED arrays (plates) with optogenetic excitation in 3D cardiac tissue. We demonstrate that the threshold for direct optical excitation depends not only on irradiance but also on the spatial extent and geometry of illumination. Consequently, we show that illumination that is suprathreshold at the single-cell level or in 2D can elicit a subthreshold response in 3D myocardium because photon scattering redistributes light within the tissue. These findings highlight the importance of accounting for 3D light transport and illumination geometry when designing patterned optogenetic strategies for cardiac excitation control.
\begin{figure*}[!htbp]
	\centering 
	\includegraphics[width=0.85\textwidth, angle=0]{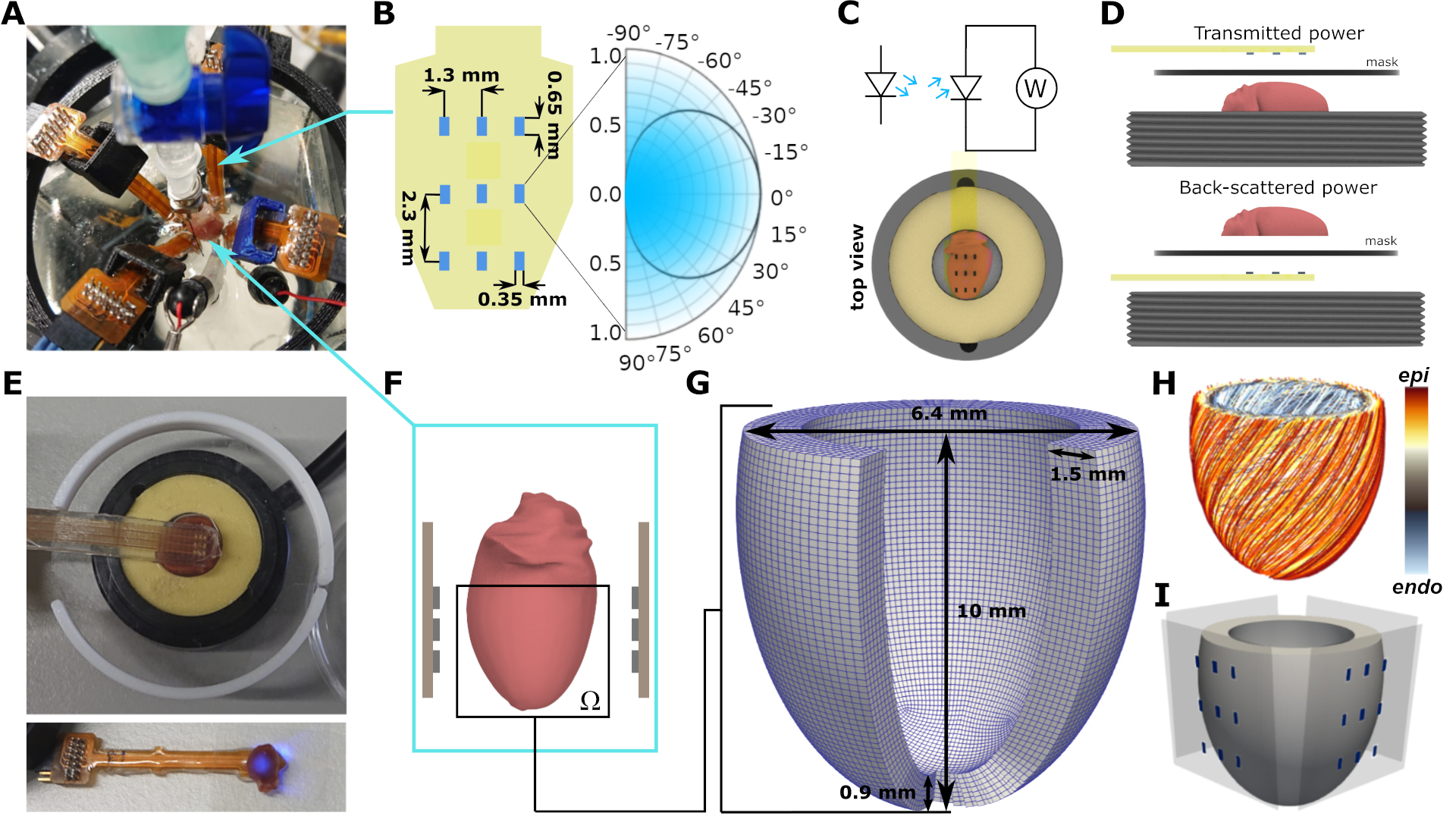}	
	\caption{ \textit{Ex vivo} and \textit{in silico} frameworks for investigating light propagation through the three-dimensional ventricular wall. 
    \textbf{A.} Langendorff setup used for \textit{ex vivo} optogenetic stimulation and defibrillation.
    \textbf{B.} Design of the $\mu$LED array and the angular light intensity distribution of a single $\mu$LED.
    \textbf{C.} Experimental configuration for the radiant power measurements shown in E (top view omits the mask for clarity).
    \textbf{D.} Heart wall positioning for transmitted power measurements (tissue facing the sensor) and back-scattered power measurements (
    $\mu$LED array positioned above the sensor).
    \textbf{E.} Setup for measuring light transmission through the ventricular wall, with the $\mu$LED array on the epicardial surface and the sensor at the endocardial surface.
    \textbf{F.} Schematic of the heart in the Langendorff configuration, showing illumination by $\mu$LED arrays positioned around the ventricular surface. 
    \textbf{G.} Three-dimensional ventricular geometry used for simulations, discretized using tetrahedral finite elements.
    \textbf{H.} Myocardial fiber orientation within the computational geometry, generated using a rule-based method (see Methods).
    \textbf{I.} Arrangement of four $\mu$LED arrays (gray plates) with individual $\mu$LEDs (blue) around the simulated ventricular geometry.
} 
	\label{fig:methods}%
\end{figure*}

\section*{Experimental methods}
\label{sec:methods}

Optogenetic experiments involving murine tissue complied with Directive 2010/63/EU, national legislation as well as institutional animal welfare requirements, and were approved by the responsible animal welfare authority including all associated protocols.

\subsubsection*{Animal model and heart preparation}
The optogenetic setup is depicted in Figure \ref{fig:methods}A, using a transgenic mouse model expressing the ChR2 (H134R) variant. For light transmission characterization, intact hearts were harvested from 32-week-old female C57BL/6 mice. The specimens were fixed in 5\% paraformaldehyde (PFA) for 72 hours. Following fixation, specimens were rinsed in a solution of heparin and phosphate-buffered saline (PBS), followed by a final rinse in PBS, to remove residual PFA and mitigate any potential influence of unbound fixative on the optical measurements. The left and right ventricular walls were then carefully dissected, and the septum was removed to ensure that measurements exclusively captured the light transmission path from the epicardial surface to the endocardium.

\subsubsection*{Transmission characterization system}
Cardiac wall light transmission was characterized using a custom optical test bench designed to isolate bulk tissue transmittance from boundary and edge artifacts (Figure\ref{fig:methods}C, D). The optical source consisted of a custom $3 \times 3$  $\mu\text{LED}$ array with a center wavelength of $\lambda = \SI{470}{\nano\meter}$. Each $\mu\text{LED}$ measured $0.65 \times 0.35$ \si{\milli\meter\squared}, and the LEDs were arranged in a rectangular array with row and column spacings of $2.3$ \si{\milli\meter} and  $1.3$ \si{\milli\meter}, respectively. The angular distribution of the light source was characterized by a beam viewing angle ($2\theta_{1/2}$) of \SI{140}{\degree}, as specified by the manufacturer (Figure\ref{fig:methods}B).  

The radiant power ($\phi$) was quantified using a PM100D power meter and a calibrated S120VC optical power sensor (both Thorlabs) positioned directly beneath the sample. To minimize stray light and peripheral scatter, a BFP1 blackout mask (Thorlabs) was placed between the source and the sample. This precision aperture restricted the optical path to the central zone of the $\mu\text{LED}$ array. Furthermore, all measurements were conducted in a dark-room environment to minimize background noise.

The prepared right ventricular (RV) and left ventricular (LV) myocardial samples were mounted on a $\SI{0.13}{\milli\meter}$ thick glass coverslip protecting the sensor aperture. To minimize Fresnel reflections and eliminate air-gap interfaces ($n = 1.00$) between the tissue and the glass ($n \approx 1.52$), a $\SI{10}{\micro\liter}$ droplet of PBS ($n \approx 1.335$, \citep{janeiro2021refractive}) was used as an optical index-matching fluid. The tissue was gently lowered onto the droplet, relying on capillary action to create a continuous, bubble-free interface that approximated the myocardial refractive index ($n \approx 1.40$, \citep{jacques2013optical}).

Three distinct optical power parameters were recorded for each sample. The incident power ($\phi_0$) was defined as the total radiant flux passing through the BFP1 mask in the absence of tissue. The transmitted power ($\phi_T$) was the radiant flux exiting the distal side of the myocardium and reaching the sensor (Figure\ref{fig:methods}D). The backscattered power ($\phi_{\text{B}}$) was the radiant flux reflected from the proximal boundary. The internal transmittance ($T_{\text{i}}$) was subsequently calculated as:
\begin{equation}
    T_{\text{i}} = \frac{\phi_T}{\phi_0 - \phi_{\text{B}}}\times100 \%
\label{eq:internal-transmission}    
\end{equation}

The propagated standard deviation of the optical transmission ($\sigma_{T_\text{i}}$) was determined using first-order error propagation for independent variables defined as:
\begin{equation}
    \sigma_{T_\text{i}} = T_i \cdot \sqrt{ \left( \frac{\sigma_{\phi_T}}{\mu_{\phi_T}} \right)^2 + \frac{\sigma_{\phi_0}^2 + \sigma_{\phi_{\text{B}}}^2}{(\mu_{\phi_0} - \mu_{\phi_{\text{B}}})^2} }
\end{equation}
where $\mu$ and $\sigma$ denote the arithmetic mean and sample standard deviation of the respective measured optical power variables. 

This approach decouples the surface reflectance from the bulk transmission, thereby isolating the attenuation occurring within the myocardial wall.

\subsection*{Computational methods}

\subsubsection*{Idealised anatomy}
In our simulations, we approximated the anatomical structure of the mouse ventricles by an idealized prolate spheroidal geometry~\citep{moulton2017simulation,guccione1995finite} (Figures~\ref{fig:methods}F, G). The simulation domain had an apico-basal length of $\approx 1$~cm and a basal diameter of $0.64$~cm. Wall thickness was modelled as non-uniform, increasing from $0.9$~mm at the apex to $1.5$~mm at the base. The interventricular septum was excluded to isolate light-transport effects in a simplified geometry.

\subsubsection*{Light transport in myocardial tissue}

Spatially patterned illumination was prescribed to reproduce
the experimental $\mu$LED arrangement
(Fig.~\ref{fig:methods}E). Each $\mu$LED was modeled
as an independent generalized Lambertian emitter, with
an angular emission profile proportional to
$\cos^m\theta$, where $m=0.65$.
The irradiance contribution of each emitter at the
epicardial surface was calculated by accounting for
inverse-square geometric spreading and the local
angle of incidence~\citep{Palitharathna2025}.
Assuming mutually incoherent sources, the irradiance
contributions from all active $\mu$LEDs were linearly
superposed. The resulting spatial distribution was
normalized to define the dimensionless Robin
boundary-source pattern $g_{\mathrm{LED}}$.

Light propagation through the ventricular myocardium
was modeled using the steady-state diffusion
approximation to the radiative transfer equation
~\citep{Bruegmann2016,Bishop2006,Haskell1994}.
The scalar field $\Phi(\mathbf{r})$
was obtained by solving the boundary-value problem
\begin{align}
-\nabla\cdot
\left(D_{\mathrm{light}}\nabla\Phi\right)
+\mu_a\Phi
&=0
&&\text{in } \Omega,
\label{eq:scattering}\\
D_{\mathrm{light}}
\frac{\partial\Phi}{\partial n}
+\alpha\Phi
&=g
&&\text{on } \partial\Omega,
\label{eq:light_robin}
\end{align}
where $\Omega$ denotes the ventricular tissue domain,
$D_{\mathrm{light}}$ is the optical diffusion
coefficient, and $\mu_a$ is the optical absorption
coefficient. The volumetric source term was set to
zero because illumination was introduced exclusively
through the tissue boundary.

The Robin boundary condition accounts for diffuse
light escape and partial internal reflection at the
tissue interface. Here,
$\partial\Phi/\partial n=\nabla\Phi\cdot\mathbf{n}$
denotes the outward normal derivative, with
$\mathbf{n}$ the outward unit normal.
The dimensionless Robin coefficient is defined as
\begin{equation}
\alpha=\frac{1}{2A},
\qquad
A=\frac{1+R_{\mathrm{eff}}}
{1-R_{\mathrm{eff}}},
\label{eq:light_alpha}
\end{equation}
where $R_{\mathrm{eff}}$ is the effective internal
diffuse-reflection coefficient
(see ~\ref{app:weakform}).

The normalized Robin boundary source was prescribed
as
\begin{equation}
g(\mathbf{r})=
\begin{cases}
g_{\mathrm{LED}}(\mathbf{r}),
&\mathbf{r}\in\Gamma_{\mathrm{LED}},\\[4pt]
0,
&\mathbf{r}\in
\partial\Omega\setminus\Gamma_{\mathrm{LED}},
\end{cases}
\label{eq:light_boundary_source}
\end{equation}
where $\Gamma_{\mathrm{LED}}\subset\partial\Omega$
denotes the illuminated epicardial region.
Thus, the prescribed boundary source determines
the spatial distribution of incoming illumination,
whereas the Robin condition accounts for diffuse
light escape over the entire tissue boundary.

For blue-light stimulation, the optical parameters
were set to
$D_{\mathrm{light}}=0.18\,\mathrm{mm}$ and
$\mu_a=0.52\,\mathrm{mm}^{-1}$, representative of
cardiac tissue at the corresponding wavelength
~\citep{Bruegmann2016}.
The resulting solution $\Phi(\mathbf{r})$ describes
the relative spatial distribution of the diffuse
optical field, including attenuation with depth
and lateral spreading due to tissue scattering.

Following the numerical solution of the optical
diffusion boundary-value problem, the resulting
fluence-rate field $\Phi(\mathbf{r})$ was normalized
by its maximum value over the ventricular domain.
The normalized spatial distribution was defined as
\begin{equation}
\widehat{\Phi}(\mathbf{r})
=
\frac{\Phi(\mathbf{r})}
{\displaystyle\max_{\mathbf{x}\in\overline{\Omega}}
\Phi(\mathbf{x})},
\label{eq:light_normalization}
\end{equation}
where $\overline{\Omega}=\Omega\cup\partial\Omega$
denotes the closure of the ventricular domain.
This normalization preserves the relative spatial
distribution of light within the tissue while
allowing the optical stimulus amplitude to be
specified independently.

To couple the light transport model with the
optogenetic activation model, the normalized
fluence-rate distribution was scaled by a
prescribed optical stimulus amplitude $I_0$:
\begin{equation}
E_{\mathrm e}(\mathbf{r})
=
I_0\widehat{\Phi}(\mathbf{r}),
\label{eq:light_scaling}
\end{equation}
where $I_0$ is expressed in
$\mathrm{mW/mm^2}$ and represents the maximum
fluence rate within the computational domain.
This formulation allows different optical
stimulation amplitudes to be investigated
by varying $I_0$ without recalculating the
relative spatial distribution of light.
The resulting spatially varying fluence rate
$E_{\mathrm e}(\mathbf{r})$ provides the local
optical input to the ChR2 kinetic model,
thereby linking light transmission within
the ventricular wall to the activation of
light-sensitive membrane channels.

\subsubsection*{Photocurrent formulation}

The optogenetic response was modeled using
the four-state ChR2
kinetic formulation described by
\citet{Williams2013} and
\citet{boyle2015computational}.
In this model, the local optical fluence rate
$E_{\mathrm e}(\mathbf{r})$ determines the
light-dependent transition rates between
the closed and open channel states.
Consequently, spatial variations in light
penetration produce corresponding variations
in ChR2 activation throughout the ventricular
tissue.

The resulting light-induced photocurrent
was calculated as
\begin{align}
I_{\mathrm{opto}}
&=
g_{\mathrm{ChR2}}G(V)(O_1+\gamma O_2)
(V-E_{\mathrm{ChR2}})S_{\mathrm{cell}}C_m,
\label{eq:opto_current}\\
G(V)
&=
10.6408-
\frac{14.6408\exp(-V/42.7671)}{V},
\label{Optomodel5}
\end{align}
where $O_1$ and $O_2$ represent the open states
of the four-state ChR2 model, and $\gamma$
denotes their relative conductance.
Here, $V$ is the transmembrane potential,
and $G(V)$ describes the voltage dependence
of the ChR2 conductance.
The parameter $g_{\mathrm{ChR2}}$ denotes
the maximal ChR2 conductance,
$E_{\mathrm{ChR2}}$ is the reversal potential,
$S_{\mathrm{cell}}$ is the model-specific
scaling factor, and $C_m$ is the membrane
capacitance.
The ChR2 parameters were set to
$E_{\mathrm{ChR2}}=0$~mV and
$g_{\mathrm{ChR2}}=0.17$~mS/cm$^2$
\citep{Bruegmann2016}, with optical
stimulation at a wavelength of
$\lambda=470$~nm. The remaining ChR2
state-transition equations and kinetic
parameters followed the formulations
of \citet{Williams2013} and
\citet{boyle2015computational}.
The local optical fluence rate
$E_{\mathrm e}(\mathbf{r})$ governs the
light-dependent transitions between ChR2
states, thereby determining the spatial
distribution of channel activation and
the resulting photocurrent
$I_{\mathrm{opto}}$.
This photocurrent induces membrane
depolarization in ChR2-expressing myocytes,
which can initiate electrical excitation
and its subsequent propagation through
the ventricular tissue.

\subsubsection*{Electrical propagation in tissue}

Electrical propagation in the mouse ventricular
myocardium was simulated using the anisotropic
monodomain reaction--diffusion formulation,
incorporating the intrinsic ionic current and
the ChR2-mediated photocurrent:

\begin{equation}
\begin{alignedat}{2}
\frac{\partial V}{\partial t}
&=\nabla\cdot(\mathbf{D}\nabla V)
-\frac{I_{\mathrm{ion}}+I_{\mathrm{opto}}}{C_m},
&\; &\text{in } \Omega,\\
\mathbf{n}\cdot\mathbf{D}\nabla V
&=0,
&\; &\text{on } \partial\Omega.
\end{alignedat}
\label{eq:monodomain_system}
\end{equation}

Here, $\mathbf{D}$ is the anisotropic diffusion
tensor describing effective electrical coupling
within the myocardium, defined as
\begin{equation}
\mathbf{D}
=
D_{\parallel}\mathbf{f}\otimes\mathbf{f}
+
D_{\perp}
(\mathbf{I}-\mathbf{f}\otimes\mathbf{f}),
\label{eq:diffusion_tensor}
\end{equation}
where $\mathbf{f}$ is the local myocardial
fiber direction, $\mathbf{I}$ is the identity
tensor, and $D_{\parallel}$ and $D_{\perp}$
are the diffusion coefficients parallel and
perpendicular to the myocardial fibers,
respectively.

The diffusion coefficients were set to
$D_{\parallel}=0.0014$~cm$^2$/ms and
$D_{\perp}=D_{\parallel}/4$.
The intrinsic ionic current $I_{\mathrm{ion}}$
was described using the mouse ventricular
electrophysiological model of
\citet{bondarenko2004computer}, as refined
by \citet{petkova2012mathematical}.

\subsubsection*{Mouse ventricular electrophysiology \label{subsec:i_ion}} 
The local myocyte level ionic currents ($I_\mathrm{ion}$) in the cardiac tissue as mentioned in Eq.\eqref{eq:bondarenko_tissue} follow from \cite{bondarenko2004computer}, incorporating the modifications introduced by \cite{petkova2012mathematical},
\begin{eqnarray}
I_{\text{ion}} &=& I_{\text{Na}} + I_{\text{CaL}} + I_{\text{pCa}} + I_{\text{Kto,f}} + I_{\text{Kto,s}} + I_{\text{Kr}} \nonumber\\
&+& I_{\text{Kur}} + I_{\text{Kss}} 
+ I_{\text{K1}} + I_{\text{Ks}} + I_{\text{NaCa}} + I_{\text{NaK}} \nonumber\\ &+& I_{\text{Cl,Ca}} + I_{\text{Cab}} + I_{\text{Nab}},
\label{eq:bondarenko_currents}
\end{eqnarray}
here, ($I_{\text{Na}}$), L-type calcium current ($I_{\text{CaL}}$), calcium-activated chloride current ($I_{\text{Cl,Ca}}$), transient outward potassium currents ($I_{\text{Kto,f}}$ and $I_{\text{Kto,s}}$), steady-state outward potassium current ($I_{\text{Kss}}$), and rectifier potassium currents ($I_{\text{Kr}}$, $I_{\text{Kur}}$, $I_{\text{K1}}$, and $I_{\text{Ks}}$). It further includes the electrogenic Na$^+$/Ca$^{2+}$ exchanger ($I_{\text{NaCa}}$) and Na$^+$/K$^+$ pump ($I_{\text{NaK}}$), together with the corresponding background currents ($I_{\text{Nab}}$, $I_{\text{Cab}}$, and $I_{\text{pCa}}$).

\subsection*{Numerical methods}
The fiber-orientation (see Fig.\ref{fig:methods}H) in the idealised ventricle was assigned using Laplace-Dirichlet rule based method suggested by~\citep{bayer2012novel, africa2023lifex}.
The monodomain equation on the idealised ventricle was solved using the finite element library \texttt{deal.II}~\citep{arndt2022deal,bangerth2007deal}, with approximately $50{,}000$ hexahedral elements of characteristic size $0.02$--$0.04$~cm.
Reaction (ionic terms) and diffusion were treated separately using operator splitting~\citep{krishnamoorthi2013numerical,roshan2026mechano}, with semi-implicit $\theta$-discretization~\citep{stuart1998dynamical}. The ionic currents and associated rates were integrated using the Rush-Larsen scheme  with a time step of $\delta t=0.001$~\si{ms} \citep{marsh2012secrets}. The maximal conductance of fast sodium ($G_{\mathrm{Na}}$) was increased by a factor of $1.5$, yielding a conduction velocity of approximately $54$~cm/s~\citep{OShea2022, Vaidya_Jalife1999}.

\subsection*{Induction of reentry}
Finally, to study optogenetic defibrillation, we needed to induce ventricular fibrillation (VF) in the mouse model. Murine VF can be sustained by a single rotor or a pair of high-frequency rotors~\citep{Vaidya_Jalife1999}. In the \textit{ex vivo} experiments, VF was induced following administration of pinacidil, a pharmacological opener of ATP-sensitive potassium channels that increases the repolarisation reserve. 
The original \citep{bondarenko2004computer} model does not include the ATP-sensitive potassium current ($I_{\text{KATP}}$) because this current is inactive under physiological conditions. We formulated $I_{\text{KATP}}$ as per Eq.~\ref{eq:KATP} and appended it to the list of currents in Eq~\ref{eq:bondarenko_currents}. 
\begin{eqnarray}
I_{\text{KATP}} = G_{\text{KATP}} A_P (V-E_K), \label{eq:KATP}\
A_P = \frac{[P]}{EC50+[P]}.
\end{eqnarray}
$A_P$ represents the pinacidil-dependent activation of $I_{\text{KATP}}$. We used $EC50=3.0~\mu$M~\citep{Steinberg1988}, $G_{\text{KATP}}=0.05~\mathrm{nS/pF}$ \citep{Michailova2005}, and $[P]=100~\mu$M, corresponding to the pinacidil concentration used experimentally. Incorporation of $I_{\text{KATP}}$ shortened the action-potential duration at $80\%$ repolarization (APD$_{80}$), for $10$ Hz pacing,  from approximately $1
9.6$~ms under conditions to $1
3.4$~ms in the presence of pinacidil.
We then applied a standard S1–S2 cross-field protocol to generate a pair of scroll waves opposite chirality, each rotating at a frequency of $22$~Hz.

\section*{Results}

\subsection*{Light transmission through the ventricular wall} 

\begin{figure*}
	\centering 
	\includegraphics[width=0.95\textwidth]{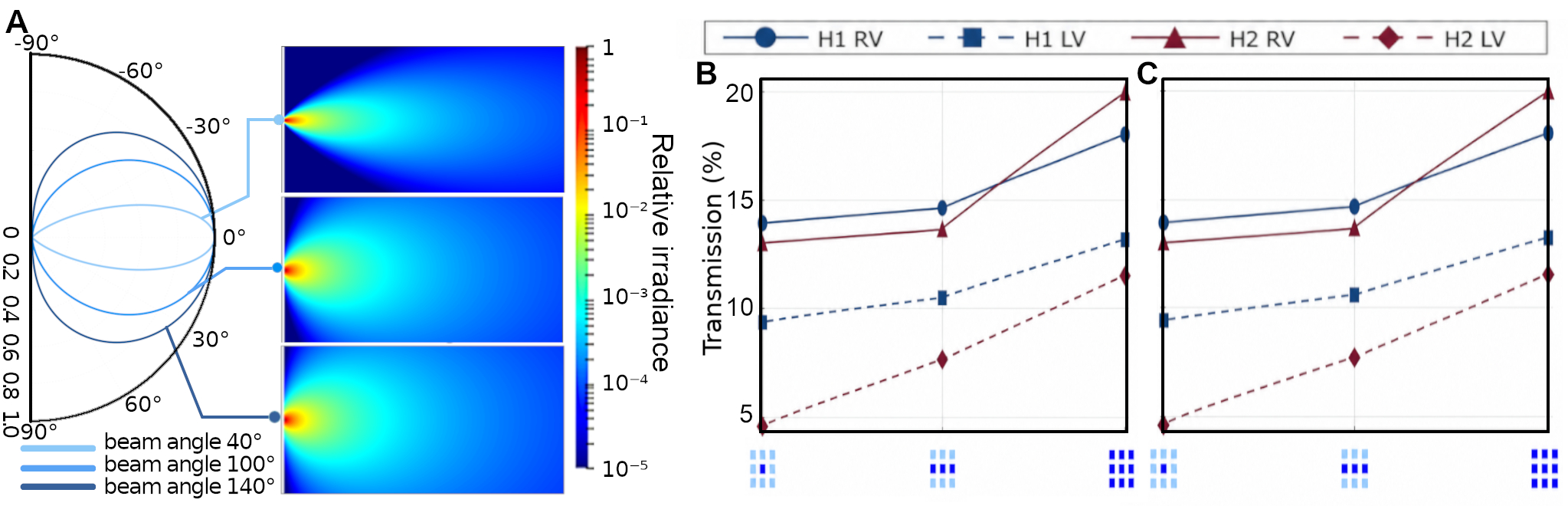}	
	\caption{\textbf{\textit{In vitro} light transmission through the ventricular wall.} (\textbf{A}) \(\mu\)LED emission profiles in air, comparing beam angles of $\SI{40}{\degree}$, $\SI{100}{\degree}$, and $\SI{140}{\degree}$. The relative irradiance maps illustrate the trade-off between peak intensity and lateral spread. (\textbf{B,C}) Internal transmission (\%) through the right ventricular (RV) and left ventricular (LV) walls of two hearts (H1 and H2) under the light intensities \SI{0.029}{\milli\watt\per\square\milli\meter} and \SI{0.145}{\milli\watt\per\square\milli\meter}. Source configurations comprised a single $\mu$LED, three $\mu$LEDs arranged in a row, and a full $3 \times 3$ array. Blue and Red denote H1 and H2, respectively; solid and dashed lines indicate RV and LV measurements, respectively.
} 
	\label{fig:results_exp}%
\end{figure*}

Although the $\mu$LED arrays used experimentally
have a fixed beam angle of $\SI{140}{\degree}$,
we computationally evaluated the irradiance
distributions in air for beam angles of
$\SI{40}{\degree}$, $\SI{100}{\degree}$, and
$\SI{140}{\degree}$ to illustrate the influence
of angular emission spread
(Figure~\ref{fig:results_exp}A).
The profiles demonstrate a trade-off between
peak irradiance and lateral illumination coverage.
A narrower beam angle ($\SI{40}{\degree}$)
produces a more directional emission pattern,
concentrating light within a smaller region
and yielding higher peak irradiance.
As the beam angle increases, the irradiance
distribution becomes progressively broader,
with reduced peak intensity and greater
lateral coverage. The $\SI{140}{\degree}$
beam angle, corresponding to the experimental
$\mu$LED arrays, therefore provides a wider
illumination footprint at the expense of
peak irradiance.

To quantify light transmission we experimentally
investigated light transmission through the
ventricular wall using two heart samples
(H1 and H2), as described in the Methods section.
Internal transmittance ($T_i$) was measured
separately in the right (RV) and left (LV)
ventricles for three illumination configurations:
a single $\mu$LED, three $\mu$LEDs arranged
in a row, and a full $3 \times 3$ array.
Measurements were performed at two incident
light intensities
that are considered subthreshold and
suprathreshold optical stimulation,
respectively, in living perfused hearts
(Figure~\ref{fig:results_exp}B,C).

We observed a clear dependence of light transmission on the number and arrangement of active sources (Figure~\ref{fig:results_exp}B,C). In both heart samples, there was a general trend toward increased transmittance as the number of active
\(\mu\)LEDs increased, with the $3 \times 3$ configuration consistently yielding the highest transmittance values across all tested conditions. This indicates that increasing the number of distributed sources does not simply expand the illuminated area, but significantly enhances the total intramural irradiance via the overlap of scattered optical fields. Notably, the RV consistently exhibited higher transmission than the LV, underscoring that light transport is inherently three-dimensional and highly sensitive to ventricular wall thickness and geometry. Furthermore, the inter-sample variability between H1 and H2 suggests that transmitted irradiance is governed by individual tissue properties rather than a universal constant. These trends were qualitatively consistent across both illumination regimes, with the $3 \times 3$ configuration providing the most robust penetration. Collectively, these findings establish that the spatial arrangement of \(\mu\)LED arrays, and specifically the use of wide-angle emission to promote the overlap of scattered fields, is a primary determinant of the myocardial optical landscape, thereby governing the efficacy of optogenetic pacing and the termination of arrhythmias. This finding may directly connect to the original light distribution by the applied light source over the epicardial surface and thus defining the anatomic and irradiance interaction.

\begin{figure*}[!htbp]
	\centering 
	\includegraphics[width=17.35cm, angle=0]{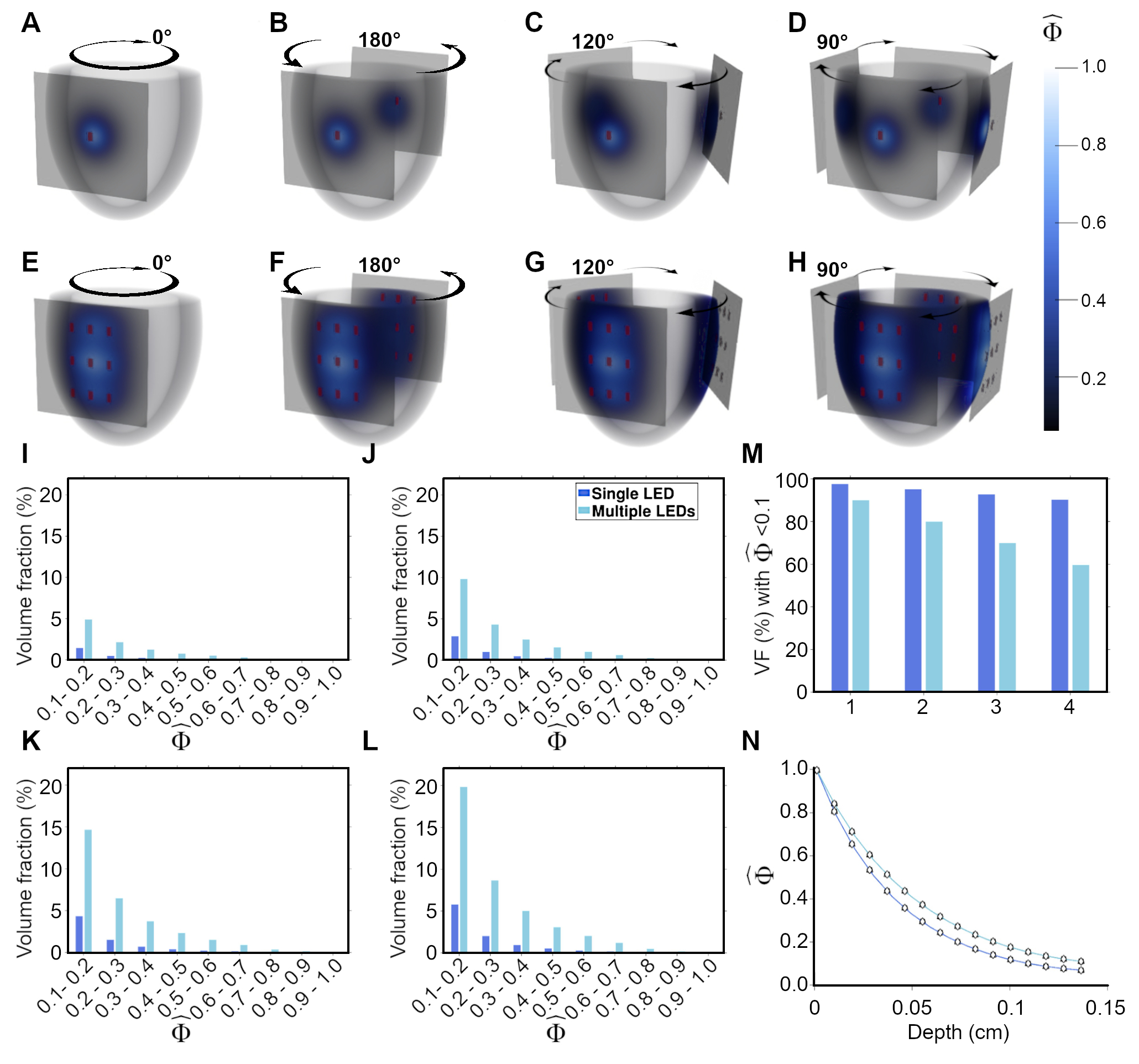}	

\caption{
\textbf{Three-dimensional light distribution in the
ventricular myocardium for different $\mu$LED
activation configurations.}
(\textbf{A--H}) Simulated normalized fluence-rate
distributions for one to four active $\mu$LED
plates, with angular separations of $180^\circ$,
$120^\circ$, and $90^\circ$ for two, three, and
four plates, respectively. Each plate had either
its central $\mu$LED (\textbf{A--D}) or all nine
$\mu$LEDs (\textbf{E--H}) activated.
(\textbf{I--L}) Ventricular volume fractions
(VF) within different normalized fluence-rate
intervals, comparing the corresponding
single- and nine-$\mu$LED configurations
(\textbf{A/E}, \textbf{B/F}, \textbf{C/G},
and \textbf{D/H}, respectively).
Light blue bars indicate one active $\mu$LED
per plate, whereas dark blue bars indicate
nine active $\mu$LEDs per plate.
(\textbf{M}) Non-illuminated ventricular volume
fraction, defined by a normalized fluence rate
$\widehat{\Phi}<0.1$, for all eight configurations
shown in \textbf{A--H}.
(\textbf{N}) Normalized fluence-rate profiles
$\widehat{\Phi}$ across the ventricular wall,
from the epicardium to the endocardium, for
all eight configurations, evaluated along
a transmural line directly beneath the
central $\mu$LED of a selected plate.
\label{fig:your_label}
}

	\label{fig:results_light_profile}%
\end{figure*}

Next, we extended the computational model to
investigate (\textit{i}) the spatial redistribution
of light emitted by $\mu$LED arrays within the
ventricular wall and (\textit{ii}) the dependence
of the three-dimensional normalized fluence-rate
distribution $\widehat{\Phi}$ on the number and
spatial arrangement of light sources.
We progressively increased the number of active
$\mu$LED plates from one
(Fig.~\ref{fig:results_light_profile}A,E)
to two positioned $180^\circ$ apart
(Fig.~\ref{fig:results_light_profile}B,F),
three separated by $120^\circ$
(Fig.~\ref{fig:results_light_profile}C,G),
and four separated by $90^\circ$
(Fig.~\ref{fig:results_light_profile}D,H).
Each plate contained a $3\times3$ $\mu$LED
array, with either the central $\mu$LED
or all nine $\mu$LEDs activated.
The plates were positioned at a minimum
distance of approximately $1.1$~mm from
the curved epicardial surface, resulting
in spatially varying plate-to-surface
separations.

With a single active $\mu$LED per plate
(Fig.~\ref{fig:results_light_profile}A--D),
the imposed illumination was spatially localized. Within the myocardium,
optical scattering redistributed light laterally,
producing a broader diffuse fluence-rate
distribution, while absorption and geometric
spreading contributed to a reduction in the
fluence rate with increasing tissue depth.
Consequently, localized epicardial illumination
produced spatially extended, depth-dependent
optical fields within the ventricular wall.

When all $\mu$LEDs on each plate were activated
(Fig.~\ref{fig:results_light_profile}E--H),
the diffuse optical fields generated by
neighboring sources overlapped substantially.
Increasing the number of active plates enhanced
this spatial overlap, producing a more broadly
distributed fluence-rate field and increasing
the fraction of myocardial volume exposed to
higher relative fluence-rate levels.

To quantify these effects, we evaluated the
fraction of ventricular volume associated with
different levels of the normalized fluence-rate
distribution $\widehat{\Phi}$
(Fig.~\ref{fig:results_light_profile}I--L).
With a single active $\mu$LED per plate,
more than 90\% of the ventricular
volume exhibited very low ($\widehat{\Phi}\leq0.1$) normalised fluence-rate which we call non-illuminated.
In contrast, activating all $\mu$LEDs on each
plate significantly increased the myocardial
volume exhibiting intermediate normalized
fluence-rate values
($0.1<\widehat{\Phi}\leq0.5$),
with this effect becoming more pronounced
as the number of active plates increased.

To further characterize light penetration
through the ventricular wall, we extracted
transmural profiles of the normalized
fluence-rate field along a line extending
from the epicardial to the endocardial surface
and passing through the center of a $\mu$LED
common across all configurations
(Fig.~\ref{fig:results_light_profile}A--H).
Across the investigated configurations,
the fluence rate decreased approximately
exponentially with tissue depth. At the
endocardial surface, the normalized fluence
rate reached approximately $6\%$ of its
corresponding epicardial value for
configurations with a single active $\mu$LED
per plate and approximately $11\%$ for
configurations with fully activated plates.
The transmural attenuation profiles were
largely similar across configurations within each activation scheme, suggesting that overlap between diffuse
optical fields from neighboring plates
does not influence the transmural fluence-rate profile.

Together, these results demonstrate that
increasing the number and spatial density
of active light sources broadens the
three-dimensional distribution of diffuse
light within the myocardium. The overlap
of scattered optical fields increases
the fraction of ventricular tissue exposed
to higher relative fluence-rate levels
and improves relative light delivery
to deeper myocardial regions, including
the endocardium.

\begin{figure*}[!htbp]
	\includegraphics[width=17.35cm, angle=0]{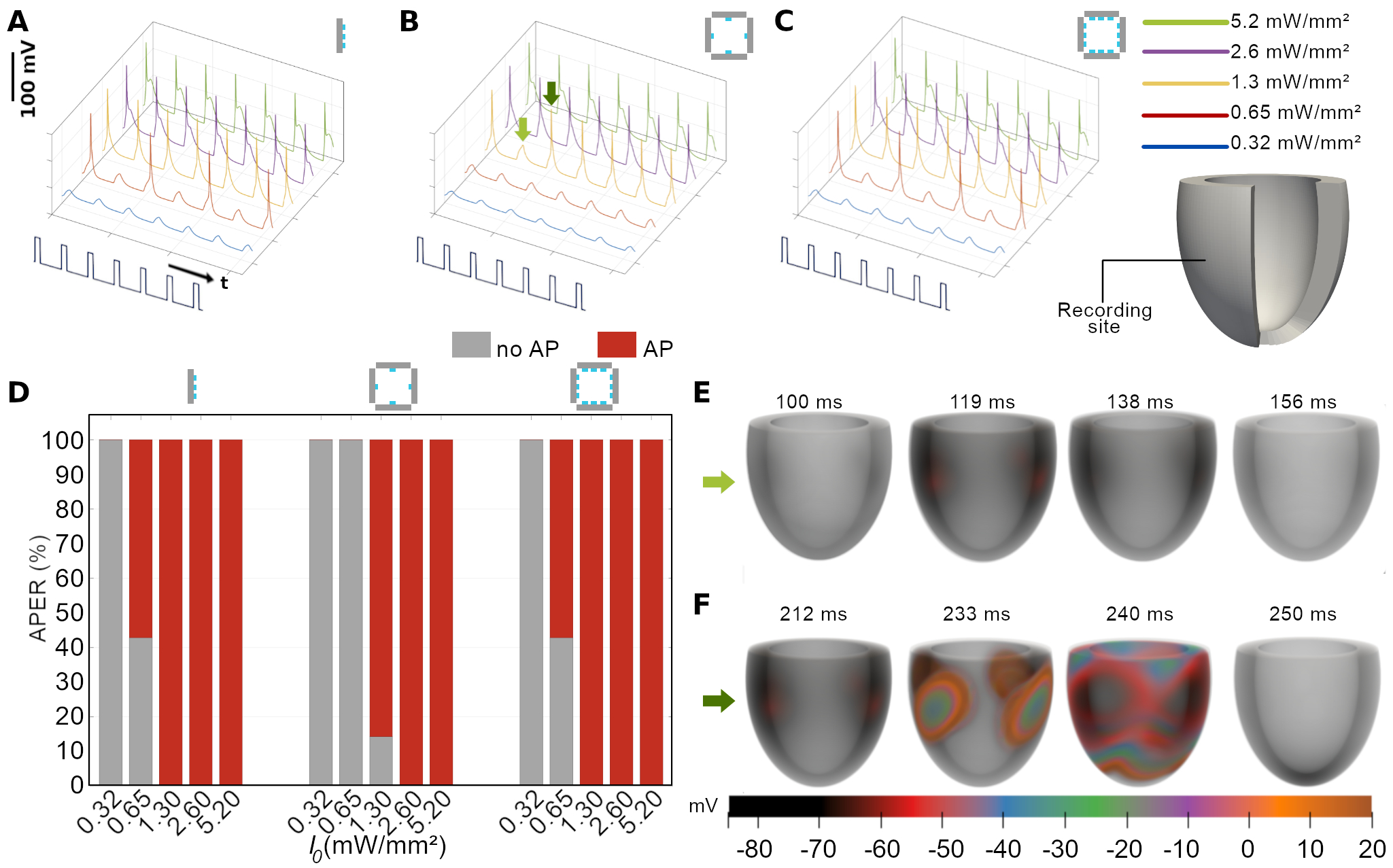}	
	\caption{\textbf{Optical pacing responses under asymmetric and symmetric illumination}. Membrane-potential responses at the apical endocardium and the epicardial site receiving maximum irradiance during pulsed illumination at $10$~Hz and duration $20$ ms. \textbf{A.} asymmetric illumination from one array with nine active $\mu$LEDs. \textbf{B.} symmetric illumination from four active $\mu$LEDs separated by $90^\circ$. \textbf{C.}  symmetric illumination from four fully active $\mu$LED arrays separated by $90^\circ$. Responses are compared at various applied irradiances values $I_0=0.32$, $0.65$, $1.3$, $2.6$, and $5.2$~mW/mm$^2$. \textbf{D.} Action potential elicitation rate (APER), defined as the percentage of optical pulses that successfully elicit an action potential, for each illumination configuration and irradiance. \textbf{E-F.} Volume plots of the (\textbf{E}) sub-, and (\textbf{F}) suprathreshold cardiac electrical response to external illumination from four arrays, each with one active $\mu$LED, at an irradiance of $I_0=1.3~\mathrm{mW/mm^2}$. Green arrows on the timeseries in \textbf{B} indicate the pulses visualized in (\textbf{E}) and (\textbf{F}).
} 
	\label{fig:excitation_threshold}    
\end{figure*}
\begin{figure*}[t!]
    \centering
    \includegraphics[width=17.35cm]{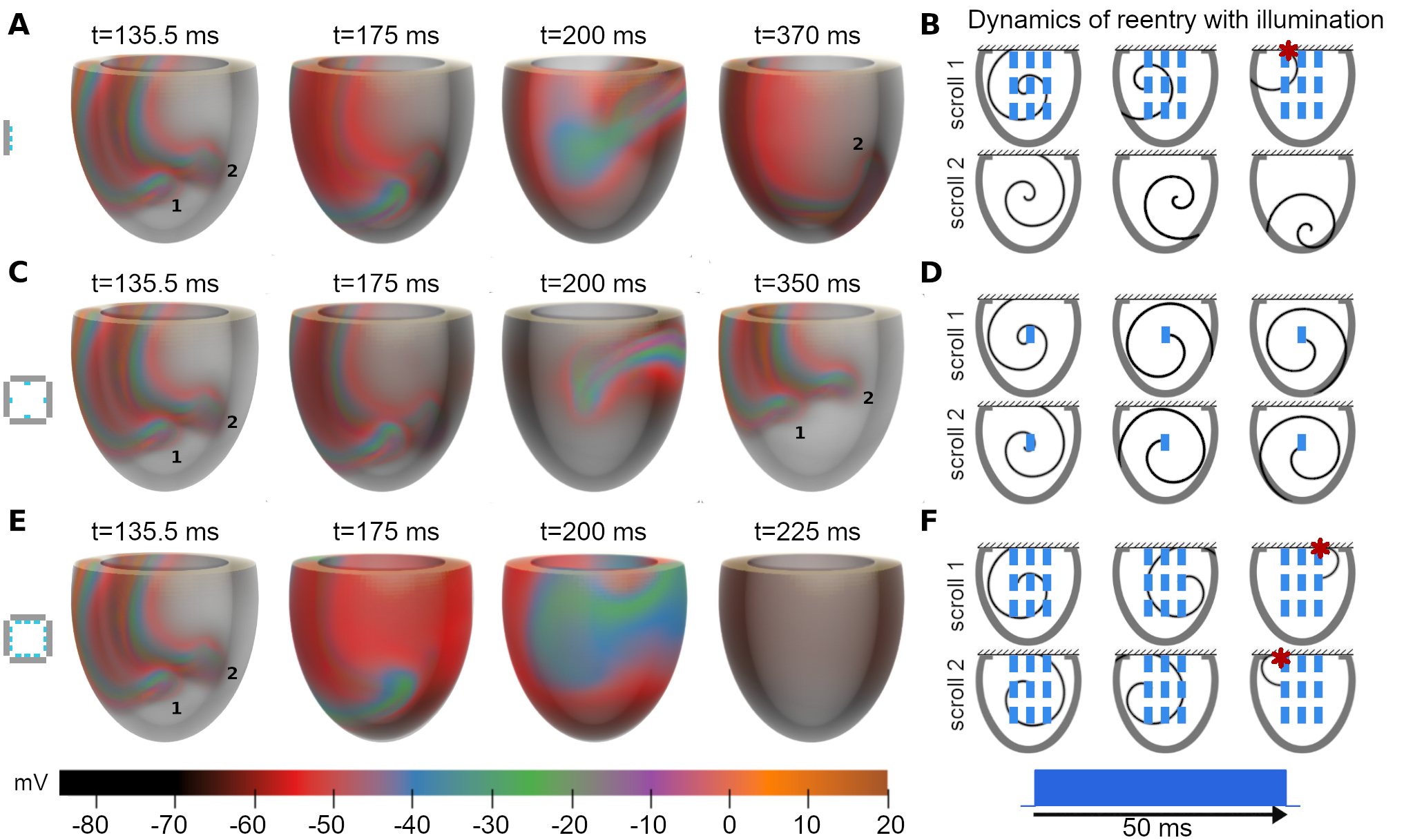}
    \caption{Effect of illumination configuration on optogenetic termination of ventricular fibrillation sustained by two counter-rotating scroll waves. Optical stimulation comprised $50$~ms pulses at an irradiance of $\Phi = 1.3~\mathrm{mW/mm^2}$. \textbf{A.} A single fully active $\mu$LED array terminated the scroll wave on the illuminated side, while the opposite wave persisted. \textbf{C.} Four arrays with one active $\mu$LED per array displaced both scroll waves towards light-induced depolarised regions, where they continued rotating without termination. \textbf{E.} Four fully active arrays initially anchored both scroll waves to light-induced heterogeneities and subsequently guided them towards the ventricular base, where they terminated at the inexcitable atrio-ventricular boundary. \textbf{B}, \textbf{D} and \textbf{F} Schematics of the scroll-wave dynamics shown in \textbf{A}, \textbf{C} and \textbf{E}, respectively. The red asterisks indicate the collision of the scroll core with the inexcitable atrio-ventricular boundary, leading to its termination.}
    \label{fig:defibrillation}
\end{figure*}

\subsection*{Impact on cardiac excitation threshold}

Different illumination patterns produce distinct
spatial distributions of light within the ventricular
wall. To investigate how these differences influence
the electrical response of optogenetically modified
cardiac tissue, we examined membrane potential
responses during optical pacing of the epicardial
site with the maximum incident irradiance reaching the 
central (row 2, column 2) $\mu$LEDs on each plate.

Three illumination configurations were compared:
(i) asymmetric illumination using a single plate
with all nine $\mu$LEDs activated
(Fig.~\ref{fig:excitation_threshold}A);
(ii) symmetric illumination using four plates
separated by $90^\circ$, with one active $\mu$LED
per plate (Fig.~\ref{fig:excitation_threshold}B);
and (iii) symmetric illumination using four plates
separated by $90^\circ$, with all nine $\mu$LEDs
activated per plate
(Fig.~\ref{fig:excitation_threshold}C).
Optical stimuli were delivered at 10~Hz, within
the physiological range of mouse heart rates.
The peak internal fluence rate $I_0$, used to
scale the normalized optical field
$\widehat{\Phi}$, was systematically varied
to assess how illumination intensity and
spatial distribution influence electrical excitation.

At $I_0=0.32$~mW/mm$^2$, none of the configurations
elicited action potentials, indicating subthreshold
stimulation. At $I_0=0.65$~mW/mm$^2$, configurations
with all nine $\mu$LEDs activated per plate exhibited
intermittent capture, with approximately one action
potential elicited for every two optical pulses
(Fig.~\ref{fig:excitation_threshold}A,C).
This corresponded to an action potential elicitation
rate (APER), defined as the percentage of optical
pulses that elicited an action potential, of
approximately 50\% over the observation period
(Fig.~\ref{fig:excitation_threshold}D).
Thus, this stimulus intensity was sufficient to
produce intermittent excitation with fully activated
plates but remained subthreshold for the configuration
with a single active $\mu$LED per plate.

At $I_0=1.3$~mW/mm$^2$, the single-$\mu$LED-per-plate
configuration elicited action potentials following
nearly every optical pulse, with an APER approaching
90\% (Fig.~\ref{fig:excitation_threshold}D).
Increasing $I_0$ to 2.6~mW/mm$^2$ resulted in
reliable 1:1 capture for all three configurations.
Figures~\ref{fig:excitation_threshold}E--F
illustrate the ventricular electrical responses
to two successive optical stimuli for the
configuration shown in
Fig.~\ref{fig:excitation_threshold}B.
The subthreshold stimulus produced a localized
membrane depolarization without initiating a
propagating action potential, whereas the
suprathreshold stimulus triggered an excitation
wave that propagated through the ventricular
myocardium. The corresponding optical stimuli
are indicated by green arrows.

\subsection*{Optogenetic defibrillation}

Having established how illumination patterns influence
intramural light distribution and optical excitation
thresholds, we next investigated their effectiveness
in terminating ventricular fibrillation (VF).
We simulated a fibrillatory state sustained by two
counter-rotating scroll waves with a rotation
frequency of approximately 22~Hz.
Each simulation lasted 400~ms, with optical
stimulation initiated at $t=150$~ms, after the
scroll waves had stabilized. A train of $50$-ms
optical pulses was delivered with a period of
$100$~ms at a maximum fluence rate of
$I_0=5.2$~mW/mm$^2$.
Three illumination configurations were examined
(Fig.~\ref{fig:excitation_threshold}):
(i) one plate with all nine $\mu$LEDs activated,
(ii) four plates with one active $\mu$LED per plate,
and (iii) four plates with all nine $\mu$LEDs
activated per plate.

The three configurations produced distinct
scroll-wave responses
(Fig.~\ref{fig:defibrillation}).
These differences emerged during the first
optical pulse and evolved over subsequent
stimulation cycles.
Illumination from a single fully activated plate
terminated the scroll wave on the illuminated
side of the ventricle, whereas the contralateral
scroll wave persisted
(Fig.~\ref{fig:defibrillation}A,B).
Thus, elimination of one reentrant source was
insufficient to terminate VF.
Illumination from four plates with one active
$\mu$LED per plate also failed to terminate VF
(Fig.~\ref{fig:defibrillation}C,D).
Both scroll waves shifted toward regions of
optically induced depolarization and continued
rotating around them, consistent with anchoring
to light-induced electrophysiological
heterogeneities.

In contrast, illumination from four fully
activated plates successfully terminated both
scroll waves
(Fig.~\ref{fig:defibrillation}E,F).
The waves initially exhibited anchoring near
regions of optically induced depolarization,
followed by migration toward the ventricular
base, where they terminated upon reaching
the basal boundary of the computational domain.
Complete termination occurred after first optical pulse .
Together, these results indicate that, under
the simulated conditions, effective VF termination
depends on sufficient spatial coverage of the
intramural light field to eliminate both
sustaining reentrant sources.

\section*{Discussion}

This study investigated how the spatial arrangement of $\mu$LED arrays around an idealized mouse ventricle influences intramural light transport, optical excitation, and the termination of reentrant activity. By combining angular $\mu$LED emission profiles with three-dimensional light diffusion \citep{Haskell1994,Bishop2006} and optogenetic electrophysiology \citep{Bruegmann2016}, we examined the relationship between epicardial illumination and the resulting electrical response.

The simulated optical fields demonstrate that the epicardial irradiance pattern does not directly represent the light distribution within the myocardium. Absorption attenuates light with depth, whereas scattering redistributes it laterally, allowing contributions from neighbouring $\mu$LEDs to overlap. Consequently, the intramural optical field depends on source arrangement, ventricular geometry, and tissue optical properties. This agrees with \citet{Bishop2006}, who demonstrated the importance of three-dimensional photon diffusion in cardiac optical mapping. Although their study addressed optical recording, the underlying transport principles are also relevant to optogenetic stimulation.

In our framework, the calculated epicardial irradiance distribution was normalized and prescribed as the spatial profile of the optical boundary source. The resulting three-dimensional fluence-rate field was subsequently normalized by its maximum value, yielding $\widehat{\Phi}$, while the stimulus amplitude was introduced separately through $I_0$. Thus, $\widehat{\Phi}$ represents the relative intramural light distribution rather than the absolute fraction of emitted optical power transmitted through the tissue.

The simulated transmural profiles exhibited approximately exponential attenuation from the epicardium to the endocardium. For a ventricular wall approximately 1.5~mm thick and a minimum plate-to-epicardium distance of approximately 1~mm, the relative endocardial fluence rate increased from approximately 6\% with one active $\mu$LED to 11\% with all nine $\mu$LEDs activated. This difference reflects the contribution of overlapping optical fields to light availability at depth. These values are relative to the normalized simulated field and should not be interpreted as absolute transmission fractions. For comparison, \citet{zgierski2020cardiac} reported an exponential attenuation length of approximately 446~$\mu$m for blue light at 456~nm in cardiac tissue. Nevertheless, light availability at depth depends on wall thickness, source extent, and boundary conditions, making a single transmural profile insufficient to characterize distributed illumination.

Source positioning also influenced the intramural optical field. Varying the minimum plate-to-epicardium distance between 0.1, 1.1, and 2.1~mm altered the epicardial irradiance distribution and corresponding transmural fluence-rate profiles (\ref{app:epi_LED_sep_dep}). Because the epicardial surface is curved, the local source-to-tissue separation varies across each plate. These findings emphasize the importance of source positioning when designing epicardial $\mu$LED systems.
For fixed optical properties and boundary conditions, the linear diffusion model assumes that normalized light transmission is independent of the applied optical amplitude. Experimental measurements through the left and right ventricular walls supported this behaviour over the investigated irradiance range. The measured transmission was of the same order of magnitude as the simulated relative endocardial fluence rate and exhibited consistent trends with tissue thickness and illumination configuration. However, experimental transmission and normalized simulated fluence rate are distinct optical quantities, limiting direct quantitative comparison.

Coupling the optical field to ChR2 kinetics and ventricular electrophysiology revealed configuration-dependent excitation thresholds. During pacing at 10~Hz with 20-ms optical pulses, reliable 1:1 capture was achieved across all three configurations at $I_0=2.6$~mW/mm$^2$, the lowest tested intensity producing this response. At $I_0=0.65$~mW/mm$^2$, fully activated $\mu$LED arrays produced intermittent capture, whereas four plates with one active $\mu$LED each failed to initiate propagating excitation. These results indicate that the intensity required for optical capture depends on illumination configuration rather than local stimulus amplitude alone. This behaviour is consistent with electrotonic loading, whereby photocurrent generated within illuminated tissue must sufficiently depolarize neighbouring myocardium to initiate propagation \citep{langen2025optogenetic}. Accordingly, both local light intensity and the spatial extent of tissue recruitment influence excitation. Supporting this interpretation, \citet{zgierski2020cardiac} reported that increasing illumination from one to two back-to-back LEDs reduced the irradiance-based rheobase from approximately 13.3 to 6.5~mW/mm$^2$, while radiant-flux rheobases remained similar. However, increasing the number of active $\mu$LEDs in our simulations changes both spatial coverage and total optical input. Separating these contributions will require comparisons at matched total power or pulse energy.

The importance of intramural illumination coverage was further demonstrated in the defibrillation simulations. A fibrillatory state sustained by two counter-rotating scroll waves \citep{Vaidya_Jalife1999} was subjected to 50-ms optical pulses repeated every 100~ms. A single fully activated plate eliminated the scroll wave on the illuminated side, while the contralateral wave persisted. Four plates with one active $\mu$LED each also failed to terminate reentry, with the waves continuing to rotate around regions of optically induced depolarization, consistent with anchoring to electrophysiological heterogeneities.
In contrast, four fully activated plates eliminated both scroll waves. Following initial changes in their trajectories, the waves migrated toward the ventricular base and terminated at the computational boundary. These findings suggest that effective defibrillation requires sufficient intramural illumination to influence all reentrant sources. Defibrillation failure with four sparsely activated plates further indicates that circumferential source placement alone is insufficient. Unlike optical pacing, which requires the initiation of propagating excitation, defibrillation requires the elimination of existing reentrant activity.

Finally, several limitations should also be considered. Although the diffusion approximation efficiently describes multiply scattered light, its accuracy is reduced near sources and boundaries, particularly in thin tissue \citep{Dehghani2009}. Predictions also depend on tissue optical coefficients, refractive-index mismatch, and geometrical representation \citep{Bishop2006}. Furthermore, the normalized optical model does not independently quantify total emitted or absorbed energy, and defibrillation was evaluated for a prescribed two-scroll-wave state and stimulation protocol. Future studies should assess sensitivity to optical properties, source positioning, and ventricular geometry, including the interventricular septum. Evaluating different reentrant states and stimulation phases, together with independent optical and electrophysiological validation, will help establish the generalizability of these findings.

\section*{Summary and conclusions}

We developed a computational framework coupling $\mu$LED emission, three-dimensional light diffusion, ChR2 kinetics, and ventricular electrophysiology to investigate patterned optogenetic stimulation of the mouse ventricle. Experimental measurements of light transmission through mouse ventricular tissue provided complementary evidence of the effects of tissue thickness and illumination configuration.

Our findings demonstrate that the spatial distribution of intramural light, rather than the epicardial illumination pattern alone, governs the electrical response. Increasing the number and spatial coverage of active $\mu$LEDs enhanced optical recruitment and reduced the stimulus intensity required for excitation. However, successful optical pacing did not necessarily ensure termination of reentrant activity.

In the simulated fibrillatory state, complete termination was achieved only with four fully activated $\mu$LED plates, highlighting the importance of distributed intramural illumination for controlling multiple reentrant sources. Although further validation across anatomical geometries, optical properties, and arrhythmia states is required, the proposed framework provides a basis for evaluating and optimizing $\mu$LED configurations for cardiac optogenetic stimulation and defibrillation.

\section*{Acknowledgments}
 The authors want to thank in particular D. Kaltenborn and C. von Bibra for their contribution to the tissue measurements, and Dr. Holger Nobach for valuable discussions.

\section*{Funding}
The optogenetic murine model was developed receiving funding by the European Community's Seventh Framework Programme FP7/2007-2013 under grant agreement number HEALTH-F2-2009-241526. Additional support was provided by the DZHK e.V., the Leibniz Association and the Max Planck Society. RM would like to thank the Agence Nationale de la Recherche for funding received under grant agreement number ANR-22-CPJ2-0083-01.

\bibliographystyle{apsrev4-2}
\bibliography{references}

\newpage
\appendix

\onecolumngrid

\section{\label{app:weakform}
Weak Form of the Steady-State Diffusion Equation
for Light Transport}

\subsection{Strong form}

Under the diffusion approximation to the radiative
transfer equation, the dimensionless scalar field
$\Phi(\mathbf{r})$, representing the relative
diffuse fluence-rate distribution, satisfies
\begin{align}
-\nabla\cdot
\left(D_{\mathrm{light}}\nabla\Phi\right)
+\mu_{\mathrm{a}}\Phi
&= 0 \quad \text{in } \Omega,
\label{eq:app:strong}\\
D_{\mathrm{light}}
\frac{\partial\Phi}{\partial n}
+\alpha\Phi
&= g \quad \text{on } \partial\Omega.
\label{eq:app:light_robin}
\end{align}
where $D_{\mathrm{light}}$ is the optical diffusion
coefficient and $\mu_{\mathrm{a}}$ is the optical
absorption coefficient. Illumination is introduced
exclusively through the tissue boundary.

The Robin coefficient is defined as
\begin{align}
\alpha=\frac{1-R_{\mathrm{eff}}}
{2(1+R_{\mathrm{eff}})},
\label{eq:app:alpha}
\end{align}

and $R_{\mathrm{eff}}$ is the effective internal
diffuse-reflection coefficient at the interface
between the scattering tissue and its surroundings.

The outward normal derivative is defined as
$\partial\Phi/\partial n
=\nabla\Phi\cdot\mathbf{n}$,
where $\mathbf{n}$ denotes the outward unit normal
to the tissue boundary.

The normalized Robin boundary source is prescribed
over the illuminated epicardial region
$\Gamma_{\mathrm{LED}}\subset\partial\Omega$:
\begin{align}
g(\mathbf{r})=
\begin{cases}
g_{\mathrm{LED}}(\mathbf{r}),
& \mathbf{r}\in\Gamma_{\mathrm{LED}},\\[4pt]
0,
& \mathbf{r}\in
\partial\Omega\setminus\Gamma_{\mathrm{LED}}.
\end{cases}
\label{eq:g_boundary}
\end{align}

Here, $g_{\mathrm{LED}}$ is the dimensionless,
normalized Robin boundary-source pattern obtained
from the spatial irradiance distribution of the
active $\mu$LEDs.

\subsection{Weak form}

To derive the weak formulation, the governing
equation \eqref{eq:app:strong} is multiplied by
a test function $w\in H^1(\Omega)$ and integrated
over the computational domain $\Omega$.
Applying integration by parts yields
\begin{equation}
\begin{aligned}
&\int_{\Omega}
D_{\mathrm{light}}
\nabla\Phi\cdot\nabla w
\,\mathrm{d}\Omega
-
\int_{\partial\Omega}
D_{\mathrm{light}}
\frac{\partial\Phi}{\partial n}
w\,\mathrm{d}S+
\int_{\Omega}
\mu_{\mathrm{a}}\Phi w
\,\mathrm{d}\Omega
=0.
\end{aligned}
\label{eq:weak_intermediate}
\end{equation}

From the Robin boundary condition
\eqref{eq:app:light_robin},
\begin{align}
D_{\mathrm{light}}
\frac{\partial\Phi}{\partial n}
=g-\alpha\Phi.
\label{eq:app:normal_flux}
\end{align}

Substituting this relation into
\eqref{eq:weak_intermediate}, the weak formulation
is obtained as follows:

Find $\Phi\in H^1(\Omega)$ such that, for all
$w\in H^1(\Omega)$,
\begin{equation}
\begin{aligned}
&\int_{\Omega}
D_{\mathrm{light}}
\nabla\Phi\cdot\nabla w
\,\mathrm{d}\Omega
+
\int_{\Omega}
\mu_{\mathrm{a}}\Phi w
\,\mathrm{d}\Omega+
\int_{\partial\Omega}
\alpha\Phi w
\,\mathrm{d}S
=
\int_{\Gamma_{\mathrm{LED}}}
g_{\mathrm{LED}}w
\,\mathrm{d}S.
\end{aligned}
\label{eq:final_no_source}
\end{equation}

\subsection{Estimate of the boundary parameter
$\alpha$}

For a tissue--air interface, the refractive
indices are approximated as
$n_{\mathrm{tissue}}\simeq1.4$ and
$n_{\mathrm{air}}\simeq1.0$.
The relative refractive index is therefore
\begin{equation}
n_{\mathrm{r}}
=\frac{n_{\mathrm{tissue}}}{n_{\mathrm{air}}}
\simeq1.4.
\label{eq:relative_index}
\end{equation}

The effective internal diffuse-reflection
coefficient is estimated using the empirical
approximation~\cite{Groenhuis1983}:
\begin{equation}
\begin{aligned}
R_{\mathrm{eff}}
=-1.44\,n_{\mathrm{r}}^{-2}
+0.71\,n_{\mathrm{r}}^{-1}
+0.668
+0.0636\,n_{\mathrm{r}}
\simeq{} 0.5295.
\end{aligned}
\label{eq:Reff}
\end{equation}

The corresponding Robin boundary coefficient is
\begin{equation}
\alpha
=\frac{1-R_{\mathrm{eff}}}
{2(1+R_{\mathrm{eff}})}
\simeq0.1538.
\label{eq:robin_coefficient}
\end{equation}

\section{Calculation and normalization of the
LED irradiance distribution on the epicardial surface \label{app:surface_prof_calc}}

The spatial irradiance distribution incident on the
epicardial surface was calculated by representing
each $\mu$LED as an extended emitting surface
discretized into multiple emitting points.
For each emitting point, its contribution to
every receiving point on the epicardial surface
was evaluated by accounting for the angular
emission profile, the local orientation of the
receiving surface, and the distance between
the emitting and receiving points.

The angular emission profile was described using
a generalized Lambertian model proportional to
$\cos^m(\beta)$, where $\beta$ denotes the angle
between the LED emission normal and the direction
connecting the emitting point to the receiving
surface point, and $m$ is the Lambertian emission
order. The projection of incident light onto
the epicardial surface was accounted for through
$\cos(\theta)$, where $\theta$ is the angle between
the incident light direction and the local
receiving-surface normal. Geometric spreading
was described by the inverse-square law.

Accordingly, the relative irradiance contribution
at an epicardial surface point $\mathbf{r}$
from the $j$th emitting point of the $i$th
$\mu$LED was calculated as
\begin{equation}
E_{ij}(\mathbf{r})
\propto
\frac{
\cos^m(\beta_{ij})
\cos(\theta_{ij})
}{
\|\mathbf{r}-\mathbf{r}_{ij}\|^2
},
\label{eq:app:point_irradiance}
\end{equation}
where $\mathbf{r}_{ij}$ denotes the position
of the emitting point, $\beta_{ij}$ is its
emission angle, and $\theta_{ij}$ is the
incidence angle at the receiving epicardial
surface point.

The total relative irradiance distribution
was obtained by summing the contributions
from all emitting points of all active
$\mu$LEDs:
\begin{equation}
E_{\mathrm{LED}}(\mathbf{r})
=
\sum_{i=1}^{N_{\mathrm{LED}}}
\sum_{j=1}^{N_i}
\frac{
\cos^m(\beta_{ij})
\cos(\theta_{ij})
}{
\|\mathbf{r}-\mathbf{r}_{ij}\|^2
},
\label{eq:app:total_led_irradiance}
\end{equation}
where $N_{\mathrm{LED}}$ is the number of active
$\mu$LEDs and $N_i$ is the number of discrete
emitting points representing the $i$th $\mu$LED.
Only geometrically valid contributions from
emitting points directed toward the receiving
surface were included.

The resulting surface irradiance distribution
was subsequently normalized by its maximum
value over the epicardial surface:
\begin{equation}
\widehat{E}_{\mathrm{LED}}(\mathbf{r})
=
\frac{
E_{\mathrm{LED}}(\mathbf{r})
}{
\displaystyle
\max_{\mathbf{r}\in\Gamma_{\mathrm{epi}}}
E_{\mathrm{LED}}(\mathbf{r})
},
\label{eq:app:surface_irradiance_normalization}
\end{equation}
where $\Gamma_{\mathrm{epi}}$ denotes the
epicardial surface.

The normalized distribution
$\widehat{E}_{\mathrm{LED}}(\mathbf{r})$
characterizes the relative spatial pattern
of illumination independently of the absolute
optical power. This distribution was used
to prescribe the normalized Robin boundary
source:
\begin{equation}
g_{\mathrm{LED}}(\mathbf{r})
\propto
\widehat{E}_{\mathrm{LED}}(\mathbf{r}),
\qquad
\mathbf{r}\in\Gamma_{\mathrm{LED}}.
\label{eq:app:led_robin_source}
\end{equation}

The resulting boundary-value problem was then
solved to obtain the relative diffuse fluence-rate
field $\Phi(\mathbf{r})$ within the ventricular
tissue, which was subsequently normalized by
its maximum value as described below.

\subsection{Calculation of the volume statistics}

Given the
ventricular computational domain $\Omega\subset\mathbb{R}^3$, discretized into
$N_{\mathrm{el}}$ hexahedral finite elements
$\Omega_e$.
The spatial distribution of light within the
ventricular volume is characterized by the
dimensionless normalized fluence-rate field
$\widehat{\Phi}(\mathbf{r})$.

For each hexahedral element, the element volume
$V_e$, volume-integrated normalized fluence rate
$\mathcal{F}_e$, and element-averaged normalized
fluence rate $\overline{\widehat{\Phi}}_e$
are defined as
\begin{align}
V_e
&= \int_{\Omega_e}\mathrm{d}V,
\label{eq:element_volume}\\
\mathcal{F}_e
&= \int_{\Omega_e}
\widehat{\Phi}(\mathbf{r})\,\mathrm{d}V,
\label{eq:integrated_fluence}\\
\overline{\widehat{\Phi}}_e
&= \frac{\mathcal{F}_e}{V_e}
= \frac{1}{V_e}
\int_{\Omega_e}
\widehat{\Phi}(\mathbf{r})\,\mathrm{d}V.
\label{eq:element_average}
\end{align}
The volume integrals were evaluated numerically
using tensor-product Gaussian quadrature over
each hexahedral element. Accordingly, the
element-averaged normalized fluence rate was
approximated by
\begin{align}
\overline{\widehat{\Phi}}_e
\approx
\frac{
\displaystyle\sum_{q=1}^{N_q}
\widehat{\Phi}(\mathbf{r}_{e,q})
\left|
\det\mathbf{J}_e(\boldsymbol{\xi}_q)
\right|w_q
}{
\displaystyle\sum_{q=1}^{N_q}
\left|
\det\mathbf{J}_e(\boldsymbol{\xi}_q)
\right|w_q
}.
\label{eq:element_quadrature}
\end{align}

Here, $\mathbf{r}_{e,q}$ denotes the physical
coordinates of quadrature point $q$,
$\boldsymbol{\xi}_q$ denotes the corresponding
reference-element coordinates, $w_q$ is the
Gaussian quadrature weight, $N_q$ is the number
of quadrature points per element, and
$\mathbf{J}_e$ is the Jacobian matrix of the
mapping from the reference hexahedron to the
physical hexahedron.

\section{Effect of $\mu$LED plate-to-epicardium
distance on light distribution}
\label{app:epi_LED_sep_dep}

\begin{figure*}[!htbp]
	\centering 
    \includegraphics[width=12.35cm, angle=0]{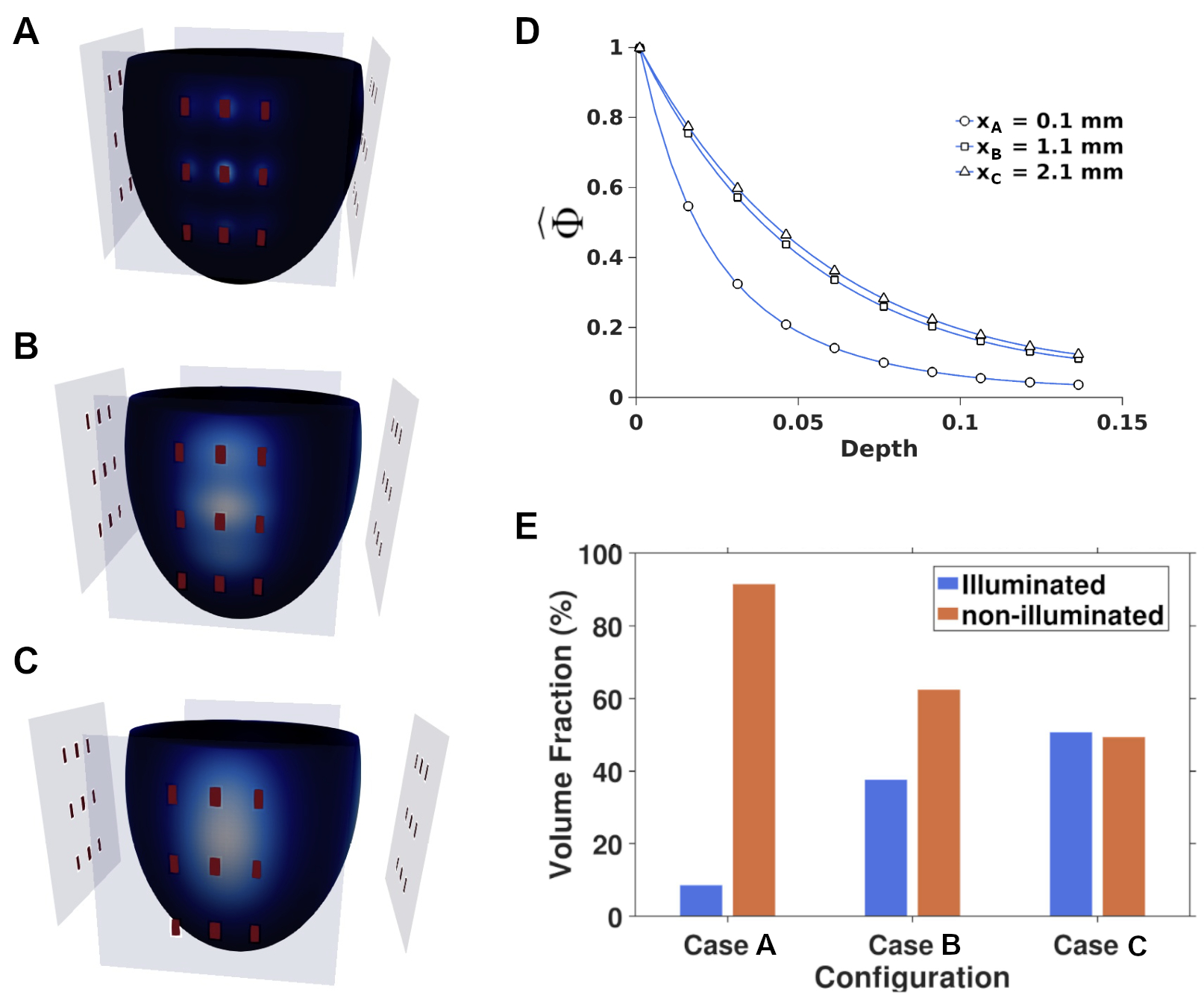}	

\caption{
\textbf{Effect of $\mu$LED plate-to-epicardium
distance on intramural light distribution.}
(\textbf{A--C}) Simulated normalized fluence-rate
distributions for four $\mu$LED plates positioned
at minimum distances of $x_A=0.1$~mm,
$x_B=1.1$~mm, and $x_C=2.1$~mm from the
epicardial surface, respectively.
(\textbf{D}) Transmural profiles of normalized
fluence rate $\widehat{\Phi}$ from the
epicardium to the endocardium.
(\textbf{E}) Ventricular volume fractions (VF)
classified as non-illuminated
($\widehat{\Phi}<0.1$) or illuminated
($\widehat{\Phi}\geq0.1$) for each distance.
\label{fig:app:dist_dep_surface_depthprofile}
}
\end{figure*}

To assess the influence of source positioning
on intramural light distribution, we simulated
four $\mu$LED plates at minimum distances of
$x_A=0.1$~mm, $x_B=1.1$~mm, and
$x_C=2.1$~mm from the curved epicardial surface
(Fig.~\ref{fig:app:dist_dep_surface_depthprofile}A--C).
Increasing the plate-to-epicardium distance
altered the surface irradiance pattern and,
consequently, the three-dimensional normalized
fluence-rate ($\widehat{\Phi}$) distribution within the ventricular
wall. These differences were reflected in the
transmural fluence-rate profiles
(Fig.~\ref{fig:app:dist_dep_surface_depthprofile}D)
and the ventricular volume fractions classified
as illuminated ($\widehat{\Phi}\geq0.1$) or
non-illuminated ($\widehat{\Phi}<0.1$)
(Fig.~\ref{fig:app:dist_dep_surface_depthprofile}E).
These results highlight the importance of
plate-to-epicardium separation in determining
the spatial distribution of optical stimulation
within the myocardium.

\end{document}